\documentclass[conference,a4paper]{IEEEtran}
\IEEEoverridecommandlockouts
\usepackage{cite}
\usepackage{amsmath,amssymb,amsfonts}
\usepackage{algorithmic}
\usepackage{graphicx}
\usepackage{textcomp}
\usepackage{xcolor}
\usepackage[acronym]{glossaries}
\def\BibTeX{{\rm B\kern-.05em{\sc i\kern-.025em b}\kern-.08em
    T\kern-.1667em\lower.7ex\hbox{E}\kern-.125emX}}
\usepackage{balance}
\usepackage[acronym]{glossaries}
\usepackage{xcolor}
\usepackage[draft]{hyperref}
\usepackage{tikz}
\usetikzlibrary{positioning, decorations.pathreplacing, arrows.meta}
\usepackage{adjustbox}
\usepackage{enumitem}
\usepackage{cleveref}

\newif\iflong
\longfalse

\newcommand{\longonly}[1]{\iflong #1\fi}
\newcommand{\shortonly}[1]{\iflong\else #1\fi}

\newcommand{\longshort}[2]{\iflong #1\else #2\fi}

\makeglossaries
\newacronym{FANETs}{FANETs}{Flying Ad-hoc NETworks}
\newacronym{FANET}{FANET}{Flying Ad-hoc NETwork}
\newacronym{VANETs}{VANETs}{Vehicle Ad-hoc NETworks}
\newacronym{MANETs}{MANETs}{Mobile Ad-hoc NETworks}
\newacronym{UAVs}{UAVs}{Unmanned Aerial Vehicles}
\newacronym{CSMA}{CSMA}{Carrier Sense Multiple Access}
\newacronym{TDMA}{TDMA}{Time Division Multiple Access}
\newacronym{SLAM}{SLAM}{Simultaneous Localization and Mapping}
\newacronym{RA-TDMA}{RA-TDMA}{Reconfigurable Adaptative Time Division Multiple Access}
\newacronym{RLDS}{RLDS}{Reinforcement Learning Distributed Synchronization}
\newacronym{RL}{RL}{Reinforcement Learning}
\newacronym{MD-MAC}{MD-MAC}{Multi-hop network based on the idea of Desynchronization MAC}
\newacronym{MLE}{MLE}{Maximum Likelihood Estimation}
\newacronym{M-TDMA}{M-TDMA}{Melodic-TDMA}
\newacronym{AWSN}{AWSN}{Aerial Wireless Sensor Networks}
\newacronym{TCXO}{TCXO}{thermal compensated crystal oscillators}
\newacronym{OCXO}{OCXO}{oven controlled crystal oscillators}
\newacronym{TREQ}{TREQ}{Time slot Ressource request}
\newacronym{PNT}{PNT}{Position Navigation Timing}
\newacronym{CCHI}{CCHI}{Control CHannel Interval}
\newacronym{SCHI}{SCHI}{Service CHannel Interval}
\newacronym{LOS}{LOS}{Line Of Sight}
\newacronym{NLOS}{NLOS}{No Line Of Sight}
\newacronym{HRMA}{HRMA}{Hop reservation multiple access}
\newacronym{FHSS}{FHSS}{Frequency Hop}
\newacronym{BSP}{BSP}{Broadcast Scheduling Problem}
\newacronym{MNF}{MNF}{Minimum Neighbors First}
\newacronym{PMNF}{PMNF}{Progressive Minimum Neighbors First}
\newacronym{RAND}{RAND}{Random}
\newacronym{MAC}{MAC}{Media Access Control}
\newacronym{A2G}{A2G}{Air-to-Ground}
\newacronym{A2A}{A2A}{Air-to-Air}
\newacronym{HAP}{HAP}{High Altitude Plateform}
\newacronym{ACK}{ACK}{Acknowledgement}
\newacronym{NACK}{NACK}{Negative Ackwnoledgement}
\newacronym{NS3}{ns-3}{Network Simulation 3}
\newacronym{NED}{NED}{Network Description Language}
\newacronym{BS}{BS}{Base Station}
\newacronym{LEACH}{LEACH}{Low-Energy Adaptative Clustering Hierarchy}
\newacronym{CH}{CH}{Cluster Head}
\newacronym{CM}{CM}{Cluster Member}
\newacronym{UAV}{UAV}{Unmaned Aerial Vehicle}
\newacronym{DATJ}{DATJ}{Doppler and timestamp joint}
\newacronym{LMAC}{LMAC}{Lightweight MAC}
\newacronym{DUSC}{DUSC}{Distributed UAV-network Simulation Coordinator}
\newacronym{MSE}{MSE}{Mean Squared error}
\newacronym{GNSS}{GNSS}{Global Navigation Satellite System}
\newacronym{WSN}{WSN}{wireless sensor networks}
\newacronym{AI}{AI}{Artificial Intelligence}
\newacronym{MERCUR}{MERCUR}{Mobility-aware Environment for Resilient Cooperative UAV timing Reference }
\newacronym{LSTS}{LSTS}{Least-Squares Time Synchronization}

\newcommand{\SIMnametitre}{MERCUR}
\newcommand{\SIMname}{\gls{MERCUR}}

\newlist{alphalist}{enumerate}{1}
\setlist[alphalist]{label=\Alph*)}
    
\begin{document}

\title{\SIMnametitre{}, a Realistic UAV Network Simulator with Decentralized Time Synchronization \& Doppler Effect\\}

\title{\SIMnametitre{}: GNSS-denied UAV Network Simulator with Decentralized Time Synchronization \& Doppler Effect\\}

\author{\IEEEauthorblockN{Corentin Gautier}
\IEEEauthorblockA{\textit{TRiBE / R\&T} \\
\textit{Inria / Safran Electronics \& Defense}\\
Paris-Saclay, France \\
corentin.gautier@inria.fr}
\and
\IEEEauthorblockN{Cedric Adjih}
\IEEEauthorblockA{\textit{TRiBE} \\
\textit{Inria}\\
Paris-Saclay, France \\
cedric.adjih@inria.fr}
\and
\IEEEauthorblockN{Eric Todeschini}
\IEEEauthorblockA{\textit{R\&T}\\
\textit{Safran Electronics \& Defense}\\
Eragny, France \\
eric.todeschini@safrangroup.com}
\and
\IEEEauthorblockN{Emmanuel Baccelli}
\IEEEauthorblockA{\textit{TRiBE / ECDF} \\
\textit{Inria / Freie Universität Berlin}\\
France / Germany \\
emmanuel.baccelli@inria.fr}
}
\maketitle

\begin{abstract}
\gls{UAV} networks have numerous civil and military applications, but their wireless communication stacks pose challenges that often differ from conventional wireless networks such as long links, high mobility, and aerial propagation effects. 
In many \gls{FANET} scenarios, the use of \gls{TDMA} is well suited for reasons similar to those in cellular or satellite systems; however, some \gls{UAV} networks face additional constraints, notably the need for fully decentralized operation with symmetric node roles and time synchronization without external references such as \gls{GNSS}, especially in GNSS-denied scenarios.
Designing such complex systems typically follows an iterative process in which protocols are specified, simulated, and then validated experimentally. Yet most existing simulators do not provide sufficient support for a suitable combination of \gls{TDMA} framing, inter-node clock desynchronization, realistic \gls{A2A} and \gls{A2G} channels,  Doppler effects, or other related features.

To address these limitations, we introduce the simulator \SIMnametitre{},  Mobility-aware Environment for Resilient Cooperative UAV timing Reference, a  network simulator for decentralized \gls{TDMA}-based \gls{UAV} networks. We compare its design and capabilities with respect to existing tools, and describe its main modules. We demonstrate its use through known time-synchronization protocols, which are highly sensitive to timing inaccuracies, in both static or mobility scenarios.
\end{abstract}


\section{Introduction}
\gls{FANETs} are a specific form of \gls{VANETs} and \gls{MANETs}: they are ad hoc networks dedicated to \gls{UAVs}, and  they differ in several characteristics from other networks. Several surveys, such as ~\cite{ hentatiComprehensiveSurveyUAVs2020a, bekmezciFlyingAdHocNetworks2013b, shakhatrehUnmannedAerialVehicles2019}, provide a good overview of the characteristics, properties, and challenges of \gls{FANETs} that should be taken into account, along with differences between variants of \gls{FANETs}.

Some of the specific features of \glspl{FANET} are the high speed of \glspl{UAV}, the mobility in three dimensions, low density of vehicles, and the flight dynamics that have implications for communication protocols. However, one of the most defining features is maybe the intended communication range \cite{ bekmezciFlyingAdHocNetworks2013b}.
For ranges on the order of hundreds of meters, unlicensed-band technologies such as IEEE 802.11 are a common choice. These technologies are used in a significant proportion of current low-cost \glspl{UAV}, as well as in many simulators and a substantial portion of the research literature.

However, for longer ranges (on the order of kilometers), specific technologies are favored. At the MAC layer, for instance, \gls{CSMA} may exhibit inefficiencies, partly due to propagation delays, whereas slotted/\gls{TDMA} systems can be a more suitable choice, for some of the reasons that also motivate their use in cellular networks and in satellite communications: tighter control and, under some conditions, better performance. 
This type of protocol and access comes with a strong constraint: the necessity to maintain accurate time synchronization (to properly define ``slots''), even in the presence of high relative speed. It is difficult yet achievable in systems with strong centralization and control as seen in cellular and satellite systems. 

Moreover, it is even more difficult, in the case that motivates our work: addressing the most resilient classes of \glspl{FANET}, namely \gls{UAV} swarms that neither rely on external \gls{GNSS} clock synchronization, nor on having (or electing) a central node which is, by nature, a single point of failure. We call such systems \emph{decentralized \glspl{FANET}}.
In this context, time synchronization becomes a formidable challenge.
The high velocity of \glspl{UAV} has consequences for the exchange model~\cite{jinNovelConsensusBasedDistributed2024}. Existing approaches, such as~\cite{tianLSTSNewTime2015} or \cite{heTimeSynchronizationWSNs2014a} for time synchronization protocols employed in static or nearly static networks, may need some adaptation for \gls{FANET} applications.

Because of the complexity of the behavior of such protocols, accurate simulators are a necessity to help their design before actual experimentation and implementation. However, many existing simulators were originally designed for low-mobility networks or address only part of the problems~\cite{jiangNetworkSimulationTools2024}; for instance, many do not offer a clock for each node, independent of the global simulator clock.  

The \gls{TDMA}-based decentralized \glspl{FANET} that we target must rely on some distributed time synchronization protocol, which serves as the basis of a \gls{TDMA} frame structure, on top of which \gls{FANET} MAC and routing protocols are constructed.
To specifically satisfy these needs, we propose the new \gls{FANET} simulator, \SIMname{}:
it features independent clocks, fine-grained integration of \gls{UAV} mobility, including dynamic propagation-delay adjustment, and Doppler shift information. It also features
channel models adapted to UAV communications (\gls{A2A}, \gls{A2G}), that are different from classical models (e.g., 3GPP urban models).

In this work, our contributions are as follows:
\begin{itemize}
    \longonly{\item An overview of some existing simulators used for \gls{FANET}}
    \item A requirements analysis for FANET simulator (in~\Cref{sec:problem-statement}).
    \item An analysis of the simulators most suitable for our \gls{FANET} study (in~\Cref{sec : Related works}),
    \item The proposition and description of \SIMname{} for \gls{FANET} evaluations (in~\Cref{sec:simul-design,sec:link-behavior}).
    \item The evaluation of \SIMname{} through the implementation of time synchronization protocols (in~\Cref{sec:evaluation}).
\end{itemize}
and we conclude in \Cref{Conclusion}.

\longonly{\section{Related Works: main simulator}
Two prominent simulators in the research community for ad-hoc networks are \gls{NS3} and OMNet++. An active community supports and develops their own works on them make it evolve.
}

\longonly{\subsubsection{\gls{NS3}}

\gls{NS3} is an open source discrete event simulator for internet system targeted primarily for research and educational use. ns-3 is licensed under GNU GPLv2 license and operates with a strong community activity. 
The simulator is designed for Linux, and was developed to replace ns-2, from the mid-90s.
It is written directly in C++, not in a high-level modeling language, and also supports Python bindings. Simulation events are simply C++ function calls, organized by a scheduler. 
ns3 is built in a modular way. A module is a set of coherent classes and functions that specify a part of the simulator. We can find different types of modules that exist from the core of the simulator, the protocols, to external modules. }

\longonly{\subsubsection{OMNet++}  

OMNeT++ is an object-oriented, modular discrete event network simulation framework. It has a generic architecture based on modules written in C++ and can be applied in various problem domains. It's not itself a simulator but rather provides infrastructure and tools for writing simulations. The \gls{NED} is used to describe the structure of a simulation model to declare simple modules and assemble them into compound modules.}

\longonly{\subsubsection{Other simulators}
Several co-simulation platforms have been proposed to support the study of \gls{FANET}, combining network simulation with realistic \gls{UAV} mobility and control models. 
As an example in ~\cite{parkDevisingDistributedCoSimulator2020} \gls{DUSC} is proposed, a distributed co-simulation framework designed which couple ns-3 with Rotors.
Several other co-simulator platforms are surveyed in ~\cite{jiangNetworkSimulationTools2024}.  }

\section{Problem Statement}
\label{sec:problem-statement}
This section describes \gls{FANET} objectives, requirements, and the features needed for an accurate decentralized simulator. 

FANET supports a wide range of applications, each with distinct communication requirements that have consequences on protocol layers \cite{shakhatrehUnmannedAerialVehicles2019}. As mentioned before, TDMA becomes a suitable solution as inter-node distances increase. Moreover, Hybrid TDMA and contention-based MAC protocols can further improve reactivity in FANET \cite{arafatMediumAccessControl2021b}. Therefore, the simulator requires an architecture that enables a generalized TDMA structure for multiple TDMA concepts and architectures' implementation. 

Second, TDMA protocols rely on synchronisation to prevent slot collisions. Evaluating protocols in GNSS-denied environments \cite{zhengMultiUAVCollaborationIMU2023}, a common case in complex electromagnetic environments, requires the simulator to model independent clocks for each node to perform time synchronisation protocol. 

Third, UAVs' swarms may rely on coordinated groups whose trajectories depend on neighbor states propagated over the wireless link \cite{nawazStudyMobilityModels2019}. This brings the necessity to couple mobility and networking inside the simulator. 

Four, relative velocities between UAVs are high enough that Doppler effects are no longer negligible and can even be leveraged for relative-motion inference. \longshort{Based on the limitations identified, we formulated the requirements as follows:}{We summarize the requirements as follows:}

\begin{alphalist}
\item \label{itm: TDMA} Generalized \gls{TDMA} for MAC/upper-layer protocols.
\item \label{itm: dec}A decentralized clock model, i.e. an independent clock for each node.
\item \label{itm: mobility} Realistic mobility models with real-world exchanges.
\item \label{itm: Doppler} The Doppler information due to node mobility.
\end{alphalist}

\section{Related works}
\label{sec : Related works}
Based on the requirements identified in the previous section, this section analyze the existing simulators.

\subsection{NS3 analysis}
\label{ns3}

\shortonly{\gls{NS3} is an open source discrete event simulator for network systems written in C++. \gls{NS3} is built in a modular way and simulation events are simply C++ method calls, organized by a scheduler.}
\longonly{The NS3 simulator is a general-purpose network simulator.}
The Wi-Fi module based on \gls{CSMA} was included early as a core structure model.
The integration of a \gls{MAC} structure based on \gls{TDMA} requires modifications on top of the basic structure. But, developing a specific \gls{MAC} as \gls{TDMA} can lead to divergence from future updates of the simulator and make it incompatible with future releases. Cellular-oriented modules in \gls{NS3}, such as the LTE module and the SNS3 satellite module, do not provide a sufficiently general TDMA framework. In \gls{NS3}, the architecture is centralized, nodes do not have their own clock model and need to refer to the simulator's clock ~\cite{ns-3projectNs3NodeClass}. A local clock module is necessary to perform time synchronization applications. In \gls{NS3}, the Doppler effect is implemented through abstract terrestrial channel models ~\cite{yanComprehensiveSurveyUAV2019b}. These models are not well-suited for \gls{FANET} scenarios, dominated by \gls{LOS} and 3D mobility. Doppler is more appropriate using a geometry-based formulation from a network level.

\longonly{Vehicles' mobility during propagation time is not considered in the basic \gls{NS3} propagation model ~\cite{noauthor_nsnam_2024}. When the distance range is growing, the propagation delay grows as well and the reception time varies as the node is moving. Applied to a dynamic network such as \gls{FANET}, reception time can impact the protocol performances specially for synchronization protocols.}

\longonly{\gls{NS3} is built for code reuse using real implementation execution in a simulated environment. ~\cite{campanileComputerNetworkSimulation2020}. But the dependency on \gls{NS3} specific API and modules shows some limitations for code porting into real hardware.} 

\emph{Gaps :} NS3 lacks of (\ref{itm: TDMA}, (\ref{itm: dec}, (\ref{itm: Doppler} w.r.t to our goals. 

\subsection{OMNET++ analysis}
\label{omnet}
\shortonly{OMNeT++ is an object-oriented, modular discrete event network simulation framework. It is not itself a simulator but rather provides infrastructure and tools for writing simulations.} In OMNeT++, we can find the same problems for a \gls{MAC} structure based on \gls{TDMA}. But contrary to \gls{NS3}, three \gls{TDMA} modules were developed. In ~\cite{fugerComNetsTDMAAbstract2021}, an idealised INET TDMA module is presented, assuming out-of-band slot allocation and focusing only on data exchange. Researchers in ~\cite{liuNISTTESIMOMNeTTennessee2016} implemented a \gls{TDMA} slot allocation for periodic process variable updates,  but the software is based on the INET framework and Mixim, which is outdated. In ~\cite{bazzounLEACHProtocolSimulation2025}, they implemented LEACH with centralized TDMA scheduling from CHs to CMs, resulting in a hierarchical TDMA structure. 

\subsubsection{INET} 

\longshort{The INET framework for OMNeT++ introduces IClock for local time works. Each node can use its own IClock instance, enabling independent drift and explicit synchronization mechanisms. However, a generalized TDMA framework based on this IClock instance is not considered.  An implementation of the \gls{LMAC} protocol ~\cite{vanhoeselLightweightMediumAccess2004} is included.}{The INET framework for OMNeT++ provides interesting per-node IClock support with drift and synchronization mechanisms. However, only the \gls{LMAC} protocol is implemented with no generalized TDMA framework ~\cite{inetprojectImplementationLMACLightweight}.} \gls{LMAC} is an energy-efficient \gls{MAC} protocol for \gls{WSN} based on a self-organized slot allocation and synchronization \gls{TDMA} scheme access. Although \gls{LMAC} relies on a specialized \gls{TDMA}-based access rather than a general-purpose \gls{TDMA} framework. The local time is not considered in the \gls{LMAC} implementation and needs to be refactored. A large part of the research has been on \gls{WSN}, but some differences with \gls{FANET} rely on the mobility, the dynamic topology and the fluctuating links. INET does not provide a UAV-specific propagation model as reviewed in ~\cite{yanComprehensiveSurveyUAV2019b} and the Doppler information is not implemented in the default framework. 

\emph{Gaps:} OMNeT++ lacks of (\ref{itm: TDMA}, (\ref{itm: Doppler} w.r.t to our goals. 

\subsection{Other simulators analysis}

A single \gls{UAV} simulator or network simulator is often insufficient, and co-simulation platforms appeared as a solution to address more complex \gls{UAV} network simulations as reviewed in ~\cite{jiangNetworkSimulationTools2024}. Co-simulation platforms such as FlyNetSim \cite{baidyaFlyNetSimOpenSource2018} or AVENS  \cite{marconatoAVENSNovelFlying2017}, are a merged between an existing network simulator (\gls{NS3}, OMNeT++) and a \gls{UAV} simulator (Ardupilot, Gazebo,...). However, as mentioned before, network simulators are not fully adapted for \gls{FANET} purposes, and the associated limitations are reflected in co-simulation platforms.

UavNetSim \cite{zhouUavNetSimv1PythonbasedSimulation2025} is a Python-based platform for \gls{UAV} network modeling and rapid prototyping. They provide a global architecture supporting routing and \gls{MAC} protocols as well as mobility models. However, the absence of a clock module and a general TDMA framework makes it unsuitable for clock synchronization applications.

\emph{Gaps:} UavNetSim lacks of (\ref{itm: TDMA}, (\ref{itm: dec}, (\ref{itm: Doppler} w.r.t to our goals.

\section{\SIMname{} Design}
\label{sec:simul-design}

In the previous section, we described  the limitations of existing simulators for \gls{FANET} simulations based on \gls{TDMA}. To fill this gap, we propose a new  simulator named \SIMname{}, tailored for \gls{FANET} simulation. \SIMname{} is also based on a modular architecture inspired by \gls{NS3} and OMNeT++. It is built in a decentralized manner based on a \gls{TDMA} structure, which we describe in the following sections.

\subsection{Motivations}

We initially considered extending \gls{NS3} or OMNeT++ and conducted a detailed analysis of both frameworks. However, several limitations were identified for our specific requirements, making direct extension unattractive. More broadly, the number of dedicated UAV simulators proposed in the literature suggests that this design space is not fully addressed by general-purpose network simulators.

Structurally, two critical requirements are: (i) a local clock model for each node, and (ii) a strong foundation to build \gls{TDMA} protocols suitable for FANETs. As highlighted in sections ~\ref{ns3} ~\ref{omnet} and in the \gls{MAC} layer implementations, existing simulators do not provide a suitable and reusable TDMA framework due to their strong focus on 802.11 variants and WSN-oriented TDMA. In addition, only OMNeT++ (with INET), provides an appropriate clock model foundation, but it is not integrated with the TDMA MAC.

The identified constraints did not correspond to a single isolated missing component. Instead, addressing them within \gls{NS3} or OMNeT++ would likely require substantial cross-cutting development. Taking into account these limitations, they motivated the design of a dedicated simulator.

\subsection{Overview}
This section provides an overview of the proposed simulator: \SIMname{}. Our simulator rests on Simpy, a process-based discrete event simulation framework based on Python. 

The simulator 
provide:

\begin{itemize}
\item Generalized \gls{TDMA} structure specifically for \gls{FANET}.
\item Support for random and controlled access MAC layers
\item Adaptable components enabling multiple strategies.
\item Decentralized design for independent node clocks.
\item Realistic mobility models with real-world exchanges.
\end{itemize}

\begin{figure}[t]
\centering
\vspace{0.03in}
\includegraphics[width=0.97\linewidth]{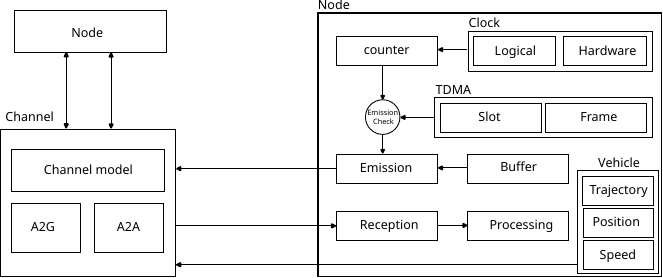} 
\caption{Structure of the Simulator}
\label{Fig : Simulator Functionment}
\end{figure}

\SIMname{} relies on a centralized event scheduler \textit{SimScheduler} that enables chronological event execution using a global time reference. However, each node maintains independent components as illustrated in the Fig.~\ref{Fig : Simulator Functionment}, we adopted a decentralized modular approach. The proposed system relies on an object-oriented design, in which each specific entity is encapsulated into a class. \textit{Node} and \textit{Channel} are the two main modules used to encapsulate all the specific modules for node behavior and the physics of the channel respectively. All secondary modules are designed to be easily replaced or adapted. 
The next section presents the modules of \SIMname{}.

\subsection{\SIMname{} Architecture}

In this section, we will describe the different modules included in the architecture. We first describe the modules within the \textit{Node} module, then present the \textit{Channel} module. 

The \textit{Node} module encapsulates all the secondary modules for the \gls{TDMA} structure and for packet exchanges. The \textit{Clock}, the \textit{TDMA}, the \textit{Counter} and the \textit{Emission check} modules are dedicated to the \gls{TDMA} structure. The \textit{Emission}, the \textit{Buffer}, the \textit{Reception}, and the \textit{Processing} modules are related to the transmission and the reception of a packet. A particular module, \textit{Vehicle}, specific to \gls{FANET}, describes the mobility of the \gls{UAV}, information used by the channel.

Time-sensitive protocols such as TDMA require two modules, \textit{Clock} and \textit{TDMA}. Using the local time provided by the \textit{Clock} module, the \textit{Counter} module determines TDMA frame and slot boundaries. Events are executed by the global scheduler, preserving temporal causality despite inter-node clock errors. In parallel, the \textit{TDMA} module stores the node's resource allocations within a time-slotted reference frame. By comparing the counter value with the slot allocation, the \textit{Emission check} determines whether a node is allowed to transmit. A \textit{Buffer} module is implemented to store different types of packets received from upper-layers. Depending on the time slot, the \textit{Emission} module is used to transmit the packet through the channel. The reception module is implemented for packet reception from the channel regarding potential interference with other node's transmission. The upper-layers are represented by the \textit{Processing} module for packet processing. 

The \textit{Channel} main module models the physical effects of the environment on signal propagation. As a \gls{FANET} can perform multiple types of communications, two modules are implemented. One is designed for \gls{A2A} communication and the other one for \gls{A2G} communication. The channel supports node mobility based on the information given by the \textit{Vehicle} module from the \textit{Node} one. This module implements the mobility of a \gls{UAV} for a node.  The channel uses the position, speed, and trajectory of the \gls{UAV} to compute the propagation delay, SNR, and Doppler for the reception packet. The clock module is presented in detail in the next section.

\subsection{Clock module}
The \textit{Clock} module enables time imperfections modeling in a \gls{TDMA} structure. As it represents the time reference for a node, applied to a network, different time references can lead to a global desynchronization. This timing offset may lead to interference, as time slots can overlap. Realistic clocks are very sensitive to the environment and can lead to different complex behaviors. The module considered is designed based on a simple model from ~\cite{simeoneDistributedSynchronizationWireless2008a}. However, \SIMname{} enables more advanced modeling, while the simple implementation sufficiently approximates clock drift.

In the paper, hardware clock and  clock are implemented, with the hardware clock $C_{h_i}(t)$ modeled as :

\begin{equation}
C_{h_i}(t) = \alpha_it + \beta_i
\end{equation}

where $\alpha_i$ represents the hardware clock skew and $\beta_i$ the hardware clock offset for a node i. On top of the hardware clock a virtual clock $C_{l_i}$ is modeled, using :

\begin{equation}
C_{l_i}(t) = \hat{\alpha_i}C_{h_i}(t) + \hat{\beta_i}
\end{equation}

where $  \hat{\alpha_i}$ and $\hat{\beta_i}$ represent the logical skew and logical offset, respectively. All the nodes use this local reference for transmission purposes. Synchronization adjusts local clocks independently of global simulation time, enabling clock-error evaluation while preserving determinism.

\section{Link behavior}
\label{sec:link-behavior}

This section covers the physical model for a packet reception sent over the channel. The description of the model is structured as the link budget section \ref{Link budget}, and then the path loss section ~\ref{path loss} for the signal received quality modeling. \longonly{Finally, the collision behavior is covered in the section ~\ref{collision behavior} for multiple packet reception management. }

\subsection{Link budget}
\label{Link budget}

In this section, we present the packet reception model considered in \SIMname{}. A transmission is considered successful if the received signal power $P_r$ is above the receiver sensitivity threshold $S_r$. This power is computed using the Friis equation, taking into account the path loss as follows: 

\begin{equation}
P_r = P_e + G_e + G_r - L_s - L_o
\end{equation}

With $P_r$ the received signal power in dBm, $P_e$, the emitted signal power in dBm, $G_e$ the emission gain antenna in dBi,  $G_r$ the reception gain antenna in dBi. $L_s$ represents the path loss regarding type of channel communication : \gls{A2G} or \gls{A2A} in dB and $L_o$ represents the other losses.

\subsection{Path Loss}
\label{path loss}
The path loss depends on the position and the type of vehicle used. Finding realistic models for path loss propagation based on our hardware equipment was non-trivial and requires further investigations regarding measurements. In our case, we implement two models: one for \gls{A2G} to perform communications between an aerial vehicle and a ground one; The second one is dedicated to \gls{A2A} communications for a two-aerial platform communication.

\subsubsection{A2G path loss}
The \gls{A2G} path loss used for the simulations is based on the simulated area. Measurements and models with parameters are given in  \longshort{~\cite{matolakAirGroundChannel2017a, matolakAirGroundChannel2017, sunAirGroundChannel2017, sunAirGroundChannelCharacterization2017}}{~\cite{matolakAirGroundChannel2017, sunAirGroundChannel2017}} for radio technology in C or L band.  The Log-distance Model is implemented :

\begin{equation}
L_s(d) = A_0 + 10 \eta \log_{10} \left( \frac{d}{d_0} \right) + X_a + \zeta F_A
\end{equation}

Where $A_0$ are the constants at the minimum valid link distance, $\eta$ is the path loss exponents, d is the distance between the emitter and the receiver, $d_0$ is the reference distance, $\zeta = -1 $ for travel toward the GS and +1 for travel away from the GS, $F_A$ is the small adjustment factors for the direction of travel, $X_a$ is zero-mean Gaussian random variable with standard deviation $\sigma_X$. 

\subsubsection{A2A path loss} implemented in the simulator for inter vehicles communications is based on ~\cite{edeMeasurementBasedLargeScale2022} using also the Log-distance model : 

\begin{equation}
L_s(d) = PL_0 + 10 \eta \log \left( \frac{d}{d_{0}} \right) + \zeta_{LOS}
\end{equation}

Where $PL_0$ represents the free space path loss, and $\zeta_{LOS}$ is a zero-mean Gaussian random variable that represents all of the large-scale characteristic losses for \gls{LOS} scenarios.

\longonly{\subsubsection{Sensitivity}

The sensitivity of a radio receiver is computed using :

\begin{equation}
S_r = N_0 + 10\log_{10}(B) + N_f + SNR_{min}
\end{equation}

$N_o$ is the thermal noise in dBm, B is the receiver bandwidth in Hz and $N_f$ is the noise figure in dB. 

The thermal noise is computed using : 

\begin{equation}
N_0 = k T = -174 [dBm]
\end{equation}

Where k is the Boltzmann constant $1.38 10^{-23}$  J/K and T represents the temperature in kelvin, 290 K. }

\longonly{\subsubsection{Packet reception} Using the above equation, let us estimate whether a transmission is successful or not. The packet reception decision regarding transmission reception can be formulated as : 

\begin{equation}
R = \left\{
    \begin{array}{ll}
        1, &  P_r > S_r \\
        0, & else
    \end{array}
\right.
\end{equation}}

\longonly{\subsection{Collision behavior}
\label{collision behavior}
The radio technology is based on half-duplex equipment using one way of emission and one way of reception. In a half-duplex mode, a node can't receive and transmit at the same time. A Simpy resource is used to model this behavior. We didn't implement a capture effect, but instead we use a blocking effect, meaning that when two signals from two different sources are received during the reception time, the two transmissions are lost.}

\longonly{\subsubsection{Reception overlap}
The reception of a packet starts at a time \textit{a} and finishes at a time \textit{b}. The reception interval ($a_i$,$b_i$) for a packet i $\in$ $\mathbb{N}$. The midpoint $m_i = \frac{a_i + b_i}{2}$ and the midpoint length $d_i = \frac{b_i-a_i}{2}$. Two packets $x$ and $y$, overlap when their reception intervals overlap, that is: 

\begin{equation}
O(x,y) = |m_x - m_y| < d_x + d_y
\end{equation}}

\section{\SIMname{} Evaluation}
\label{sec:evaluation}

This section presents the validation focuses on temporal correctness rather than logical aspects. The simulator is designed for GNSS-denied environments, priority is placed on validating its most critical components, namely time fidelity and model exchange. We first state the method used to evaluate \SIMname{}, next we cover the time synchronization protocols implemented, and then explain our simulation results. 

\subsection{Evaluation Methodology}

We evaluate two complementary aspects of \SIMname{}: (i) the consistency of its temporal exchange mechanisms, including hardware timestamping, propagation delays, and mobility-induced effects; and (ii) its computational performance in terms of simulation execution time. 

Time synchronization is already a challenge for static nodes in a network \cite{tianLSTSNewTime2015}. Applying high mobility characteristics to the nodes is even more challenging, as the propagation time varies between two records. In \cite{jinNovelConsensusBasedDistributed2024}, the authors modeled a specific time synchronization problem dedicated to \gls{UAV} networks. \gls{DATJ} used the Doppler information and a decentralized clock skew and offset consensus model to perform time synchronization for the network. 

\SIMname{} is evaluated through the implementation of established time synchronization protocols namely \gls{LSTS} \cite{tianLSTSNewTime2015} and \gls{DATJ} \cite{jinNovelConsensusBasedDistributed2024}, under mobility scenarios as clock synchronization is highly sensitive to timing inaccuracies. The simulator is also evaluated through wall-clock execution-time measurements.

\subsection{Time Sync Protocol Implementation}

Temporal exchange mechanisms were evaluated using two synchronization protocols,  \gls{LSTS} \cite{tianLSTSNewTime2015} and \gls{DATJ} \cite{jinNovelConsensusBasedDistributed2024}. 

LSTS estimates relative clock skew using a recursive least-squares approach and updates clock drift and offset compensations. Its parameters were set to $\mu$=0.3, $\rho_a$=0.5, and $\rho_b$=0.5. DATJ jointly exploits two-way timestamps and Doppler measurements to estimate clock parameters while accounting for propagation and mobility effects. The tuning parameters are set as $\rho_o = \rho_{\alpha} = 0.5$, $\rho_{\eta} = 0.2$. The number of minimal rounds to perform the protocol is set as L=5.

For the time exchange model, we constructed a TDMA frame based on two parts: the synchronisation and the data part. The synchronisation part uses two deterministic slot allocation cascades, ordered by ascending and descending node IDs, to support one-way (LSTS) and two-way (DATJ) exchanges. The data part employs ALOHA-based random access. The TDMA frame is 1 s long with a time slot length of 4 ms.

Both protocols were evaluated in a ten-node network under static and mobile conditions, using identical hardware-clock parameters and a carrier frequency of 5 GHz. In the mobile scenario, nine vehicles followed the same trajectory at the same velocity, moving away from the base station for a maximum relative velocity set at 100m/s, and none for the base station. We used an area of $(12 \times 12 \times 1)km$. The initial node-to-reference distances ranged from 100 to 900 m, reaching a maximum separation of approximately 15.5 km. 

Each 150-s simulation is repeated 20 times per synchronisation protocol and mobility condition. Nodes are initially time synchronized, aware of the number and the ID of each other. We assume that local clocks are initially synchronized via \gls{GNSS}, which is lost at the start of the simulation.

Computational performance was evaluated separately by measuring the wall-clock execution time of the simulator under the configurations considered in the performance experiment.

\subsection{Simulation Results}

Fig. ~\ref{datj_evaluation} presents the evolution of the mean pairwise logical-clock synchronization error for DATJ and LSTS under static and mobile network conditions.

Under static conditions, LSTS exhibits a drop in synchronisation error and reaches a steady-state value of approximately 1.2 µs. The residual synchronisation error represents the effect of the uncompensated propagation delays. As described in \cite{tianLSTSNewTime2015}, the logical-clock offset is updated using the difference between the transmitter's clock at the transmission instant and the receiver's clock at the reception instant. Then, the offset correction includes a bias due to propagation delay. In our simulations, the observed residual errors closely match the propagation delays, providing quantitative evidence of the coherence of \SIMname{} temporal exchange mechanisms.

Under mobile conditions, LSTS exhibits a drop in synchronisation error from the initial statement seen in static conditions. However, the evolution of propagation delays due to mobility of \gls{UAVs} introduces a bias in relative clock-skew estimation. Once the initial clock mismatches have been corrected regarding LSTS performances, this time-varying propagation bias becomes the dominant contribution of the synchronisation error. Then, we observe a linear evolution of the mean pairwise error. This behavior is observed due to the uncompensated propagation delay affecting the timestamp during the synchronization process.

In contrast, DATJ maintains a mean pairwise synchronization error of approximately 3ns independently from the mobility. The DATJ protocol need to accumulate L rounds before applying a part of the clock compensation to reach the steady-state value of 3 ns. Convergence is reached and maintained under or without mobility the DATJ protocol as mentioned in \cite{jinNovelConsensusBasedDistributed2024}. By jointly using timestamp exchanges and Doppler measurements, DATJ distinguishes clock-skew effects from the evolution of the propagation delay due to mobility.

These results demonstrate that the simulator reproduces the expected temporal behavior of both protocols and provide quantitative evidence supporting the consistency of its timestamping and propagation delay mechanisms.

\shortonly{
\begin{figure} [htbp]
\centering 
\includegraphics[width=\linewidth]{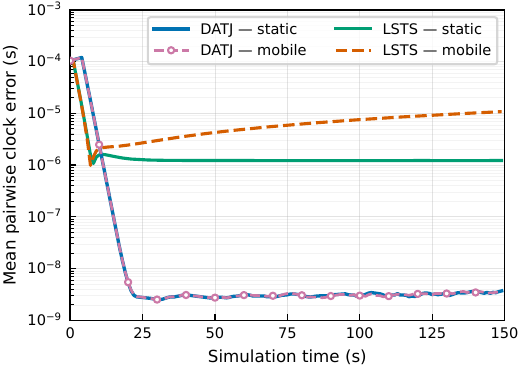} 
\caption{Logical clock differential}
\label{datj_evaluation}
\end{figure}}

\begin{figure} [htbp]
\centering 
\includegraphics[width=\linewidth]{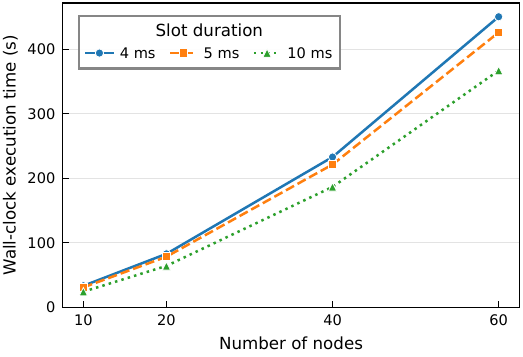} 
\caption{Execution time for 150s of simulation}
\label{walltime}
\end{figure}

Fig. ~\ref{walltime} illustrates the performance evaluations of \SIMname{} as a function of number of nodes for various slot durations. Execution time increases with network size, reaching approximately 450s for 60 nodes for a slot duration of 4ms. Moreover, the slot duration is linked with the computational costs as the TDMA scheduling generates more scheduling and communication events as the slot becomes smaller. The simulator must also handle slot transitions and transmission scheduling, introducing additional computational overhead. The results show that the simulator supports scenarios involving up to 60 nodes with explicit TDMA communication modeling.

\section{Conclusion} 
\label{Conclusion}

In this paper, we analysed the existing FANET simulators and proposed a new decentralized network simulator \SIMname{} based on a TDMA structure for FANET. We presented the architecture of the simulator and covered the specific modules designed. \SIMname{}'s modular and extensible design enables evaluation of time synchronization protocols, various MAC protocols (such as hybrid protocols), and advanced FANET mobility models.

We evaluate the model exchange part of \SIMname{} using time synchronization protocols DATJ and LSTS, over mobility scenarios. Clock synchronization is highly sensitive to timing inaccuracies, making it a relevant criterion for simulator evaluation. We demonstrated that \SIMname{} reproduces the expected temporal behavior of both protocols while supporting simulations with an increasing number of nodes, showing its scalable potential for network simulations. 

Future work will explore more complex mobility scenarios and MAC protocols to further evaluate \SIMname{}. The simulator is planned to be released as open-source software \cite{Gautier2026MERCUR}.

\bibliographystyle{IEEEtran}
\bibliography{references}

\newpage

\end{document}